\documentclass[aps,prl,reprint,superscriptaddress, nobibnotes,nofootinbib]{revtex4-2}
\usepackage{amsmath,amssymb,graphicx,bm}
\begin{document}
\title{ Superstatistics of Temperature fluctuations with transverse momentum cumulants in relativistic collisions}
\author{Sadhana Dash}
\email[Electronic address: ]{sadhana@iitb.ac.in}
\affiliation{Department of Physics, Indian Institute of Technology Bombay, Mumbai 400076, India}
\date{\today}
\begin{abstract}
A superstatistical framework is proposed to discriminate the probability distributions of fluctuating intensive quantities through connected multiparticle mean transverse momentum correlations. For independent emission at a common effective temperature, normalized third- and fourth-order cumulant ratios distinguish Gamma, Lognormal, and Inverse-gamma temperature distributions, approaching the respective pair values $(2,6)$, $(3,16)$, and $(4,30)$ in the weak-fluctuation limit. These ratios are invariant under fixed independent-source averaging. The corrections for fluctuating source numbers and non-linear momentum response is derived. A blast-wave model spectral shape demonstrates that the considered three statistical distributions remain distinguishable for identified pions, kaons, and protons within finite momentum acceptance after response corrections. The framework provides testable predictions for studying fluctuations across proton–proton, light-ion, and heavy-ion collisions.
\end{abstract}
\maketitle

\textit{Introduction---} Understanding the emergence of collective dynamics in relativistic nuclear collisions requires distinguishing fluctuations generated by independent particle-producing sources from those associated with coherent medium evolution. Event-by-event fluctuations of the mean transverse momentum ($p_{T}$)  provide information on the thermodynamic properties of the produced matter as well as its initial state fluctuations and subsequent expansion\cite{Stodolsky1995,Shuryak1997,voloshin,alice2014}. While conventional measurements of dynamical mean $p_{T}$ fluctuations mainly constrain the magnitude of the underlying fluctuations, they provide limited information about their non-Gaussian statistical structure. In this work, the conventional two-particle $p_{T}$ correlator is extended to a hierarchy of connected multiparticle momentum cumulants within a superstatistical framework\cite{BeckCohen2003}. An appropriately normalized higher-order cumulants can distinguish competing statistical distributions of effective-temperature fluctuations while remaining invariant under fixed independent-source dilution. This provides a complementary approach to investigating fluctuation mechanisms across proton–proton, light-ion, and heavy-ion collisions. Superstatistics \cite{Beck2000,Beck2001} describes ensembles with fluctuating intensive parameters. The emergence of
Tsallis-type distributions \cite{tsallis} from
intrinsic fluctuations and their phenomenological
implications for particle production in high-energy
collisions have been extensively investigated
\cite{Wilk2000,Wilk2007,Wilk2009a,Wilk2012}.
The nonextensive statistical approaches have been
successfully employed to describe hadronic $p_{T}$ spectra across different collision energies and system sizes
\cite{Cleymans2012a,Dash2018,Chakraborty2020},
while higher-order multiplicity moments have
provided complementary information on particle
production mechanisms \cite{NayakDash2019}.
A successful spectral fit, however, does not establish the probability law of event-wise temperature fluctuations. In this Letter, a joint correlation-based test of three representative statistical families, explicitly separating source dilution and nonlinear response from intrinsic non-Gaussianity is formulated.
The temperature used in this work is an effective spectral parameter, not necessarily a thermodynamic temperature of an equilibrated medium.

Let $P(T)$ denote the event-weighted distribution of a positive effective temperature, T. 
For a given temperature $T$, let particles be emitted 
independently sampled from a normalized distribution $f(p_{\rm T}|T)$. The corresponding mean $p_{T}$ is
\begin{equation}
    g(T) = \int dp_{\rm T}\, p_{\rm T} f(p_{\rm T}|T).
\end{equation}
For a common event ensemble with multiplicity $N\geq4$, the distinct-particle moments are defined as
\begin{equation}
 M_n=\left\langle\frac{\sum_{i_1\ne\cdots\ne i_n}\prod_{j=1}^n p_{T,i_j}}{(N)_n}\right\rangle_{\rm ev},\quad (N)_n=\frac{N!}{(N-n)!}.
\end{equation}
Since particles are emitted independently for a given temperature 
$T$, the conditional expectation of the product of transverse 
momenta factorizes as
\begin{equation}
    \left\langle
    p_{{\rm T},i_1} \cdots p_{{\rm T},i_n}
    \right\rangle_T
    =
    \prod_{j=1}^{n}
    \left\langle p_{{\rm T},i_j} \right\rangle_T
    = [g(T)]^n.
\end{equation}
Averaging over the event-by-event temperature distribution $P(T)$ yields
\begin{equation}
    M_n = \int dT\, P(T)[g(T)]^n
        = \left\langle [g(T)]^n \right\rangle_T.
    \label{eq:moment_correspondence}
\end{equation}
Thus, the distinct-particle $p_{T}$ moments directly reflect 
the moments of the fluctuating conditional mean transverse 
momentum $g(T)$.
The connected cumulants $K_n$ constructed from these moments 
are therefore identical to the cumulants of the fluctuating 
conditional mean transverse momentum, i.e., $K_n=\kappa_n(g)$. 
In the massless limit, considering the normalized Boltzmann 
distribution as $f(p_{\rm T}|T)=\beta^2 p_{\rm T}
\exp(-\beta p_{\rm T})$, where $\beta=1/T$, $g(T)=2T$. This leads
to the simple relation $K_n=2^n\kappa_n(T)$ and thus, connected multiparticle cumulants provide access to the underlying temperature
cumulants within the independent-emission
framework. To characterize 
the magnitude and non-Gaussian nature of the underlying 
temperature fluctuations, the relative variance 
$D=\kappa_2(T)/\bar{T}^2$ and the dimensionless cumulant ratios are defined as
\begin{equation}
    \label{ratios}
    U_3=\frac{\bar{T}\kappa_3(T)}{\kappa_2(T)^2},
    \qquad
    U_4=\frac{\bar{T}^2\kappa_4(T)}{\kappa_2(T)^3},
\end{equation}
where $\bar{T}=\langle T\rangle$ denotes the ensemble-averaged 
temperature. In the massless limit, these become $K_1K_3/K_2^2$ and $K_1^2K_4/K_2^3$. For the gamma (G) , lognormal (LN) and inverse-gamma (IG) temperature families, the integration yields
\begin{equation}\label{classes}
 (U_3,U_4)=\begin{cases}
 (2,6),&\text{G},\\
 (3+D,16+15D+6D^2+D^3),&\text{LN},\\
 \left(\frac4{1-D},\frac{6(5-D)}{(1-D)(1-2D)}\right),&\text{IG}.
 \end{cases}
\end{equation}
The fourth-order cumulant ratio for inverse-gamma expression requires $D<1/2$. These results are statistical benchmarks rather than unique identifiers of arbitrary probability laws.

Consider a system consisting of $N_s$ independent and 
statistically identical particle-producing sources, each 
characterized by a fluctuating temperature $T_i$. For equally 
contributing sources, the effective event temperature is given by
\begin{equation}
    T_{\rm eff}=\frac{1}{N_s}\sum_{i=1}^{N_s}T_i.
\end{equation}
The additivity and scaling properties of cumulants yield
\begin{align}
    \kappa_n(T_{\rm eff})
    &=\frac{1}{N_s^n}
    \sum_{i=1}^{N_s}\kappa_n(T_i) \nonumber\\
    &=N_s^{1-n}\kappa_{n,s},
    \label{eq:source_scaling}
\end{align}
where $\kappa_{n,s}$ denotes the $n$th-order temperature 
cumulant of an individual source. Although higher-order 
cumulants decrease with increasing source number, the 
dimensionless ratios defined in Eq.~(\ref{ratios}) satisfy
\begin{equation}
    U_3^{\rm eff}=U_3^s,\qquad
    U_4^{\rm eff}=U_4^s.
    \label{eq:source_invariance}
\end{equation}
These ratios therefore preserve information about the 
underlying fluctuation statistics, even when the distribution 
of the effective temperature differs from that of the 
individual sources.

In realistic collision systems, the number of particle-producing 
sources may fluctuate from event to event. Assuming that $N_s$ 
is statistically independent of the source temperatures, 
the inverse moments can be defined as $A_j=\langle N_s^{-j}\rangle$. 
The law of total cumulance then yields
\begin{align}
    \kappa_2(T_{\rm eff})&=\kappa_{2,s}A_1,\\
    \kappa_3(T_{\rm eff})&=\kappa_{3,s}A_2,\\
    \kappa_4(T_{\rm eff})&=\kappa_{4,s}A_3
    +3\kappa_{2,s}^2(A_2-A_1^2).
    \label{eq:fluctuating_sources}
\end{align}
Consequently, the cumulant ratios become
\begin{align}
    U_3^{\rm eff}
    &=U_3^s\frac{A_2}{A_1^2},\\
    U_4^{\rm eff}
    &=U_4^s\frac{A_3}{A_1^3}
    +\frac{3}{D_s}
    \frac{A_2-A_1^2}{A_1^3},
    \label{eq:source_corrections}
\end{align}
where $D_s=\kappa_{2,s}/\bar{T}^2$ is the relative 
temperature variance of an individual source. The additional 
term in the fourth-order cumulant ratio arises from fluctuations in the 
inverse source number and vanishes in the fixed-source limit. 
These results highlight the importance of controlling 
source-number fluctuations when interpreting higher-order 
mean transverse momentum cumulants across different 
collision systems. The use of narrow multiplicity classes and model-based constraints on $A_j$ is essential. 

For massive particles and a restricted $p_{T}$
acceptance, the conditional mean $g(T)$ is generally no longer 
a linear function of temperature. To account for this nonlinear 
dependence, $g(T)$ can be expanded around the mean temperature 
$T_0=\bar{T}$ as
\begin{equation}
    g(T)=g(T_0)+a\delta T+\frac{b}{2}(\delta T)^2
    +\frac{c}{6}(\delta T)^3+\cdots,
    \label{eq:response_expansion}
\end{equation}
where $\delta T=T-T_0$, and $a=g'(T_0)$, $b=g''(T_0)$, 
and $c=g'''(T_0)$ characterize the temperature response 
of the conditional mean $p_{T}$. Assuming a 
weak-fluctuation hierarchy, 
$\kappa_n(T)=O(T_0^nD^{n-1})$ for $n\geq2$, the leading 
contributions to the connected $p_{T}$ cumulants are
\begin{align}
    K_2 &= a^2\sigma^2+O(D^2),\\
    K_3 &= a^3\kappa_3+3a^2b\sigma^4+O(D^3),\\
    K_4 &= a^4\kappa_4
    +12a^3b\sigma^2\kappa_3 \nonumber\\
    &\quad +(12a^2b^2+4a^3c)\sigma^6+O(D^4),
    \label{eq:nonlinear_cumulants}
\end{align}
where $\sigma^2=\kappa_2(T)$, $\kappa_n=\kappa_n(T)$, 
and the appropriate dimensional factors are implicit in 
the remainder terms. These expressions show that the 
measured higher-order $p_{T}$ cumulants receive 
contributions from both intrinsic temperature fluctuations 
and the nonlinear response of the mean $p_{T}$
to temperature.

To separate these contributions, the dimensionless response coefficients are introduced as
\begin{equation}
    h_2=\frac{T_0b}{a},\qquad
    h_3=\frac{T_0^2c}{a},\qquad
    s=\frac{aT_0}{g(T_0)},
\end{equation}
and define the experimentally accessible momentum 
cumulant ratios as
\begin{equation}
    R_n=\frac{K_1^{n-2}K_n}{K_2^{n-1}}.
\end{equation}
The response-corrected cumulant ratios are then given by
\begin{align}
    \widehat{U}_3 &= sR_3-3h_2,\\
    \widehat{U}_4 &= s^2R_4-12h_2\widehat{U}_3
    -12h_2^2-4h_3.
    \label{correction}
\end{align}
For a non-vanishing linear response ($a\neq0$), these 
expressions recover the underlying temperature cumulant 
ratios $U_3$ and $U_4$ up to corrections of order $D$. 
Importantly, non-linear response effects enter at the same 
order as the intrinsic non-Gaussian temperature fluctuations 
and therefore cannot be neglected even in 
the weak-fluctuation limit.

The applicability of the proposed framework was investigated by using a realistic hadron $p_{T}$ distribution, the longitudinally boost-invariant 
blast-wave parametrization~\cite{Schnedermann1993},
\begin{align}
    S_a(p_{\rm T}) \propto p_{\rm T}
    \int_0^1 x\,dx\,m_{\rm T}
    &I_0\left(\frac{p_{\rm T}\sinh\rho}{T}\right)
    \nonumber\\
    \times\;&K_1\left(\frac{m_{\rm T}\cosh\rho}{T}\right),
    \label{eq:blastwave}
\end{align}
where $m_{\rm T}=\sqrt{m_a^2+p_{\rm T}^2}$ is the 
transverse mass, $\rho=\tanh^{-1}(v_s x)$ is the 
transverse flow rapidity, and $v_s$ denotes the transverse 
flow velocity at the surface. The functions $I_0$ and 
$K_1$ are modified Bessel functions.
For each hadron species, the $p_{T}$ distribution is normalized within the acceptance $0.2<p_{\rm T}<2$~GeV in natural units. A common mean temperature $T_0=0.12$~GeV, surface 
flow velocity $v_s=0.6$, and relative temperature variance 
$D=0.01$ is used to compare across the three superstatistical classes.
The connected $p_{T}$ cumulants are evaluated by integrating 
the moments of the conditional mean $p_{T}$ over 
the respective temperature distributions, thereby avoiding 
statistical fluctuations associated with finite particle 
multiplicities. The resulting response-corrected cumulant 
ratios are presented in Table~\ref{tab}. The 
underlying third- and fourth-order temperature cumulant 
ratios are recovered within approximately $2.1\%$ and 
$6.1\%$, respectively. These results demonstrate the 
effectiveness of the framework in 
distinguishing the three superstatistical classes within 
the chosen blast-wave model. 
\begin{table}[b]
\caption{Response-corrected pairs $(\widehat U_3,\widehat U_4)$ at $D=0.01$. Exact values refer to temperature cumulants.}\label{tab}
\begin{ruledtabular}\begin{tabular}{lccc}
 & Gamma & Lognormal & Inverse gamma\\
$\pi$ & (1.965,5.794)&(2.953,15.315)&(3.956,28.996)\\
$K$ &(1.987,6.029)&(2.969,15.634)&(3.963,29.249)\\
$p$ &(2.021,6.229)&(2.999,16.051)&(3.985,29.740)\\
Exact &(2,6)&(3.010,16.151)&(4.040,30.859)\\
\end{tabular}\end{ruledtabular}
\end{table}

Recently, ALICE has measured higher-order event-by-event mean $p_{T}$ fluctuations of charged particles in the kinematic
range $0.2<p_{\rm T}<3$~GeV and $|\eta|<0.8$~\cite{ALICE2024skew,ALICE2025}.
The measured observables include the intensive skewness,
standardized skewness, and kurtosis, defined respectively as
\begin{equation}
    \Gamma=\frac{K_1K_3}{K_2^2},\qquad
    \gamma=\frac{K_3}{K_2^{3/2}},\qquad
    \kappa=3+\frac{K_4}{K_2^2}.
\end{equation}
These observables allow a direct determination of the $p_{T}$
cumulant ratios introduced in the present work,
\begin{align}
    \frac{K_2}{K_1^2}
    &=\left(\frac{\gamma}{\Gamma}\right)^2,\\
    R_3&=\Gamma,\\
    R_4&=(\kappa-3)\frac{\Gamma^2}{\gamma^2}.
    \label{eq:experimental_ratios}
\end{align}
The extraction of the corresponding temperature cumulant
ratios, however, requires knowledge of the response
coefficients for each multiplicity class. For Pb--Pb collisions, the kinetic freeze-out temperature $T_{\rm kin}$, average transverse flow velocity $\langle\beta_{\rm T}\rangle$, and flow-profile exponent obtained from the ALICE blast-wave analysis of identified-hadron spectra at the corresponding charged-particle multiplicity densities~\cite{ALICE2020PbPbid} is used. The measured relative yields of pions, kaons, and protons are used to construct the charged-particle emission kernel.
For pp collisions, independent blastwave fits are performed on the spectra in the corresponding multiplicity intervals~\cite{ALICE2023mult}.
The $T_{\rm kin}$ was kept fixed, while the $\langle\beta_{\rm T}\rangle$ and profile exponent were treated as free parameters. 
To estimate the uncertainty associated with the choice of emission kernel, $T_{\rm kin}$ was varied between $0.14$ and $0.18$~GeV, consistent with the range obtained from multiplicity-dependent pp analyses~\cite{ALICE2020pp13}, together with the  consideration of free, linear, and quadratic transverse flow profiles. The envelope of these variations is taken as the systematic uncertainty associated with the emission kernel.
This uncertainty constitutes the dominant contribution to the uncertainty of the extracted temperature cumulant ratios.

\begin{figure}[t]
\centering
\includegraphics[width=\columnwidth]{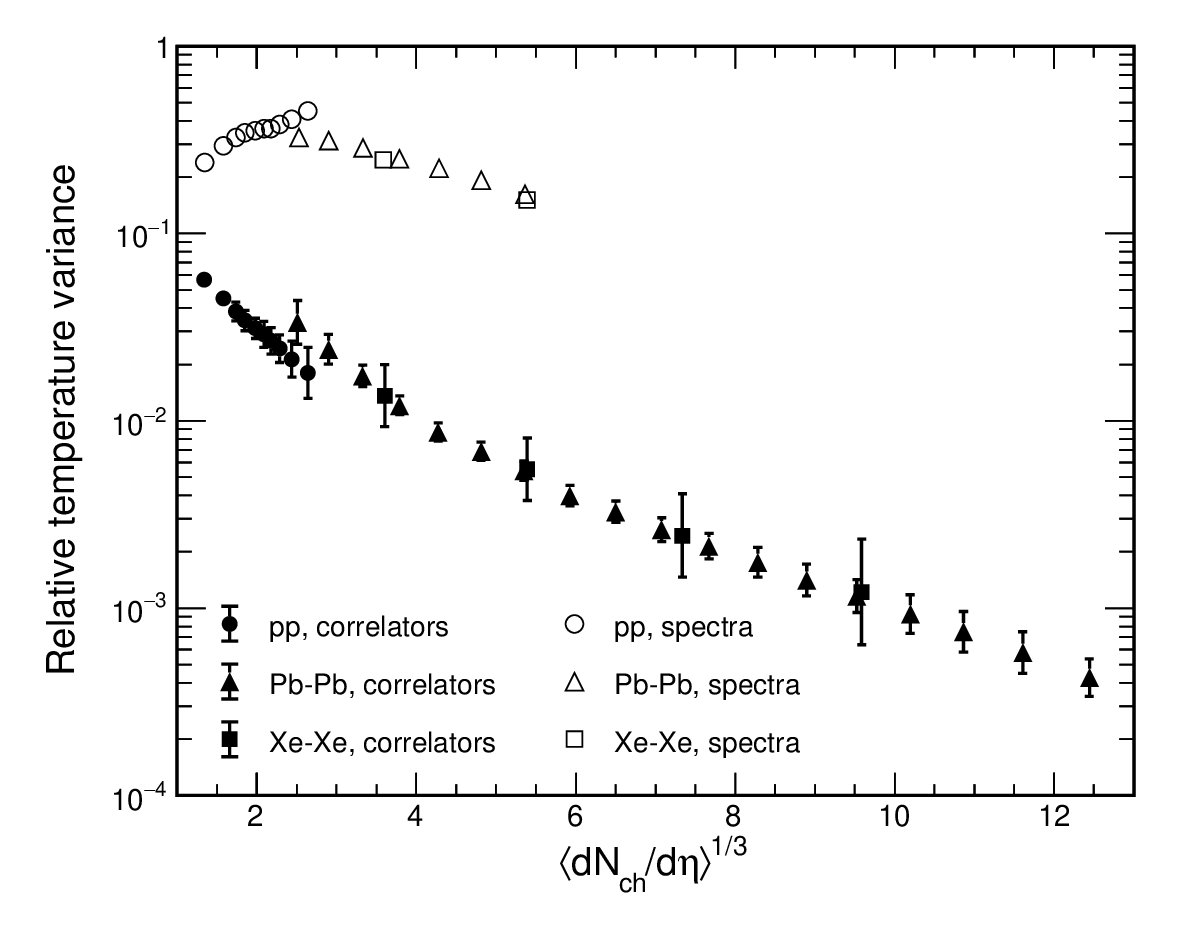}
\caption{
Relative temperature variance from the $p_{T}$ correlators, $D=K_2/(sK_1)^2$ (filled), and from superstatistical blast-wave fits to the spectra, $D_{\rm spec}$(open) for different collision systems.
}
\label{fig1}
\end{figure}

The non-extensive extensions of thermal and blast-wave
descriptions have been successfully employed to
describe hadronic $p_{T}$ spectra
\cite{Tang2009,Cleymans2012b,Cleymans2013}. In the present approach, temperature fluctuations are incorporated by averaging the normalized
conditional blast-wave emission kernel over an
inverse-gamma temperature distribution,
\begin{equation}
    F_a(p_{\rm T})=
    \int_0^\infty dT\,
    P(T;T_0,D_{\rm spec})
    f_a(p_{\rm T}|T,v_s,n),
    \label{eq:superstatistical_spectrum}
\end{equation}
where
\begin{equation}
    P(T;T_0,D_{\rm spec})=
    \frac{b^\alpha}{\Gamma(\alpha)}
    T^{-\alpha-1}\exp(-b/T),
\end{equation}
with
\begin{equation}
    \alpha=2+\frac{1}{D_{\rm spec}},\qquad
    b=T_0\left(1+\frac{1}{D_{\rm spec}}\right).
\end{equation}
Here, $T_0=\langle T\rangle$ and
$D_{\rm spec}=\mathrm{Var}(T)/T_0^2$ denote the mean
temperature and its relative variance, respectively.
The parameter $D_{\rm spec}$ is treated as an additional
free parameter in the spectral fits. The conventional
blast-wave description is recovered in the limit
$D_{\rm spec}\to0$.
This formulation provides a superstatistical generalization
of the blast-wave parametrization, corresponding to
gamma-distributed inverse-temperature fluctuations.
The analysis is performed for multiplicity classes in which both $p_{T}$ spectra~\cite{ALICE2023mult} and
higher-order $p_{T}$ correlators~\cite{ALICE2024skew}
are available. 
For Pb--Pb and Xe--Xe collisions, $T_0$ is constrained by identified-hadron blast-wave analyses and varied within $\pm15$~MeV to estimate the associated uncertainty.
The superstatistical blast-wave fits provide a satisfactory description of the measured spectra, with
$\chi^2/{\rm ndf}\lesssim1$ in most multiplicity classes.
The relative temperature variance extracted from the
spectra, $D_{\rm spec}$, lied in the ranges $0.12$--$0.38$,
$0.13$--$0.31$, and $0.10$--$0.26$ for pp, Pb--Pb,
and Xe--Xe collisions, respectively
[Fig.~\ref{fig1}].

However, the variance obtained from multiparticle $p_{T}$
correlations using Eq.~(\ref{eq:nonlinear_cumulants}) is
substantially smaller, with $D=0.005$--$0.07$ across
the three collision systems. The difference between these two estimates indicates that, within the considered emission kernel, the observed spectral broadening cannot be attributed entirely to fluctuations of a single common event temperature. Instead, the spectra may reflect temperature fluctuations at a more local level,
whose contributions to event-by-event mean $p_{T}$ fluctuations are reduced through averaging over multiple sources. The effective number of sources can therefore be estimated as
\begin{equation}
    N_s\simeq\frac{D_{\rm spec}}{D}.
    \label{eq:effective_sources}
\end{equation}
The obtained effective source number increases from
approximately $5$--$20$ in pp to $10$--$25$ in peripheral
Pb--Pb and Xe--Xe collisions. Although independent-source averaging reduces the magnitude of temperature fluctuations, the normalized cumulant ratios remain invariant for a fixed number of identical independent sources. 

\begin{figure}[t]
    \centering
    \includegraphics[width=\columnwidth]{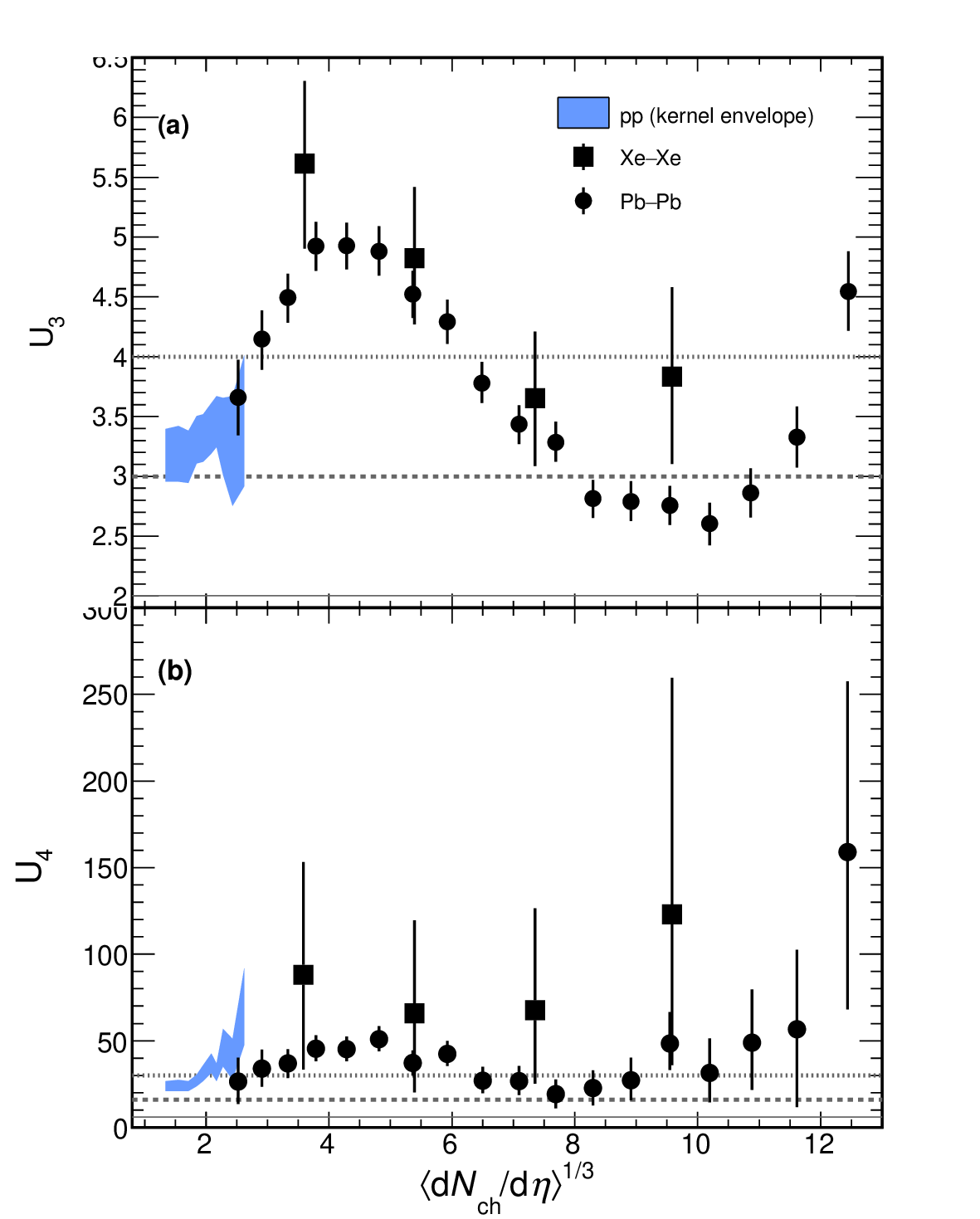}
    \caption{
    The third-order (a) and fourth-order
    (b) cumulant ratios in Pb--Pb and Xe--Xe collisions,
    obtained using the published ALICE results~\cite{ALICE2024skew,ALICE2020PbPbid}. The horizontal lines indicate the
    weak-fluctuation benchmarks for gamma, lognormal,
    and inverse-gamma temperature distributions.
    The error bars represent the propagated experimental
    uncertainties.
    }
    \label{fig2}
\end{figure}

The third-order cumulant ratio exhibits a non-monotonic centrality dependence in Pb--Pb collisions as shown in Fig.~\ref{fig2}. The Xe--Xe results exhibit a similar
behavior at comparable charged-particle multiplicities, while the most peripheral Pb--Pb results approach those obtained
in pp collisions. In the most peripheral Pb--Pb collisions,
$\widehat{U}_3$ decreases to $3.5$--$3.9$, below the
corresponding inverse-gamma predictions of $5.2$--$5.8$. In pp collisions, the extracted third-order ratio remains approximately independent of multiplicity, with a
representative value of $\widehat{U}_3\simeq3.1$.
For Xe--Xe and Pb--Pb collisions with
$\langle dN_{\rm ch}/d\eta\rangle\gtrsim50$,
the extracted values of $\widehat{U}_3=4.2$--$5.4$
are compatible with the inverse-gamma prediction of
$4.6$--$5.4$ within the emission-kernel uncertainty.
Variations of the emission kernel yield values between $2.7$ and $4.1$. These values are closer to the lognormal benchmark than to the inverse-gamma prediction of $4.5$--$6.5$.
The fourth-order ratio, $\widehat{U}_4\simeq20$--$60$,
also disfavors the gamma-temperature benchmark within the
adopted framework, although its larger kernel dependence
prevents a more definitive classification.
These observations suggest that the inverse-gamma
temperature distribution that describes the single-particle
spectra does not necessarily provide a simultaneous
description of higher-order momentum fluctuations in the
smallest collision systems.

The interpretation of higher-order cumulant ratios is
more sensitive to nonflow contributions. A nonthermal
component with a smaller normalized third-order cumulant
ratio could reduce the measured $\widehat{U}_3$, even
in the presence of inverse-gamma thermal fluctuations.
The deviations observed in pp and the most peripheral
Pb--Pb collisions may therefore reflect either a
modification of the underlying temperature statistics
or an increasing contribution from nonthermal
correlations.

These observations indicate that a single temperature
distribution combined with a fixed independent-source
structure is insufficient to describe the observed
centrality dependence. In hydrodynamic descriptions of nucleus--nucleus
collisions, fluctuations of the initial transverse
size, deposited energy, and collision geometry can
generate fluctuations in radial flow and, consequently,
in the event-by-event mean $p_{T}$~\cite{Giacalone2021,ALICEJHEP2025}.
Higher-order mean $p_{T}$ fluctuations provide
an independent test of the superstatistical interpretation
of single-particle spectra. The normalized cumulant ratios
retain information on the underlying temperature distribution
and are invariant under averaging over a fixed number of
identical independent sources. The analysis of published
ALICE measurements reveals a substantial difference between
the temperature variances inferred from the spectra and momentum correlations. Although independent-source averaging can reconcile these variances, the higher-order cumulant ratios provide additional constraints on the underlying fluctuation mechanism.
The inverse-gamma temperature distribution inferred from
the spectra is compatible with the third-order correlations
in selected nucleus--nucleus collision classes but deviates
from those extracted in pp and the most peripheral Pb--Pb
collisions. The interpretation of these deviations remains
sensitive to the emission kernel and nonflow contributions.
Future measurements with pseudorapidity gaps, identified
particles, and light-ion systems such as O--O and Ne--Ne
would provide more stringent tests of the proposed framework.
The previous studies have largely characterized
temperature fluctuations through the nonextensivity
parameter $q$ and its connection to multiplicity
fluctuations and single-particle spectra, the present
framework probes the non-Gaussian structure of the
underlying fluctuations through independent
higher-order cumulant ratios. These observables
provide constraints on the superstatistical
interpretation of particle production beyond those
obtained from spectral fits alone. The current approach tests whether single-particle spectra and multiparticle $p_{T}$ correlations originate from a common fluctuation mechanism rather than establishing thermalization.

\end{document}